\documentclass[10pt, aps,prc,twocolumn,superscriptaddress,preprintnumbers,
amsmath, 
floatfix,
longbibliography,
nofootinbib
]{revtex4-1}
\usepackage[T1]{fontenc}
\usepackage[utf8x]{inputenc} 
\usepackage{adjustbox}          
\usepackage[caption=false]{subfig}
\usepackage{url}
\usepackage{xcolor}
\usepackage{float}
\usepackage{pgfplots}
\pgfplotsset{compat=1.18}
\usepackage[pdftex,colorlinks=true, linkcolor = blue, citecolor=blue,urlcolor=blue, bookmarksnumbered=true, bookmarksopen=true]{hyperref}
\usepackage{longtable}
\usepackage{amsfonts}
\usepackage{dsfont}
\usepackage{wrapfig,bm} 
\usepackage[normalem]{ulem}
\usepackage{MnSymbol}

\usepackage{lipsum}

\usepackage{float}

\begin{document}
\title{Thermal Relaxation, Glassy Dynamics, and Collision Connectivity in Hard Sphere Systems}
\author{Matthew Kafker}
\email{Corresponding author: mmkafker.physics@gmail.com}
\affiliation{Cyclotron Institute, Texas A\&M University,
College Station, Texas 77843, USA}
\affiliation{Department of Physics, University of Washington,
Seattle, Washington 98195, USA}
\author{Gary G.\ Louw}
\email{Corresponding author: gary.louw.physics@gmail.com}
\affiliation{Department of Applied Mathematics and Theoretical Physics, University of Cambridge, Cambridge CB3 0WA, UK}
\affiliation{Department of Physics, University of Cape Town, Rondebosch, Cape Town 7701, South Africa}

\author{Xerxes D.\ Arsiwalla}
\email{x.d.arsiwalla@gmail.com}
\affiliation{Wolfram Institute for Computational Foundations of Science, IL, USA}
\date{\today}

\begin{abstract}
The relaxation of an interacting many-body system involves
the exchange of energy and momentum among its constituent particles,
but the establishment of an extensive network of interactions
need not coincide with thermal or structural relaxation. We investigate this separation of timescales in molecular dynamics simulations of hard sphere systems in the fluid, crystalline, and glassy regimes. To characterize the history of interactions, we construct a cumulative collision network (CCN) in which particles are represented by vertices and edges are formed between particles that
have collided. In all regimes considered, this network rapidly develops a giant connected component with growth closely resembling that of an Erd\H{o}s--R\'enyi (ER) random graph, motivating the definition of a characteristic connectivity time \(t_{1/2}\). Spatially localized kinetic-energy perturbations at fixed total energy strongly alter the growth of this component, while the average collision rate remains far from equilibrium for substantially longer times, demonstrating a clear separation between extensive collision connectivity and thermal relaxation. In dense glassy hard sphere systems, the rescaled giant-component dynamics remain remarkably similar to those of fluids despite strong caging and slow structural relaxation, whereas the absolute connectivity timescale and the later accumulation of new collision partners remain sensitive to density and structural organization. These results reveal a hierarchy of dynamical timescales in hard-sphere systems, from early collision-mediated connectivity to thermal and structural relaxation.
\end{abstract}

\maketitle

\section{Introduction}
Hard sphere (HS) systems provide one of the simplest many-body settings in which microscopic interactions generate a wide range of collective behavior, including fluid, crystalline, and dynamically arrested glassy regimes~\cite{alder1957phase,parisi2010mean,charbonneau2017glass,royall2024colloidal}. In event-driven hard-sphere dynamics~\cite{alder1959studies1,smallenburg2022efficient}, interactions occur entirely through instantaneous binary collisions, making the history of collisions a natural object with which to characterize the dynamics. In previous work, we introduced a notion of causal structure based on these collision events and explored its relation to equilibrium and nonequilibrium hard-sphere dynamics~\cite{kafker2025nonequilibrium}.

Here we develop this perspective using the \textbf{cumulative collision network} (CCN). Each particle is represented by a vertex, and an edge is added between two vertices once the corresponding particles have collided. The CCN is thus a time-dependent analog of the contact networks used in jamming studies~\cite{van2009jamming,torquato2010jammed}. The connectivity of the resulting graph therefore increases monotonically in time and records which particles have interacted directly over the history of the system. Different features of this graph probe different dynamical scales. At later times, for example, the number of unique collision partners per particle (i.e., its vertex degree in the CCN) distinguishes fluid, crystalline, and glassy states: particles in a fluid continue to encounter new partners, whereas particles in a dense crystal remain confined to a small set of neighbors, with glasses exhibiting heterogeneous intermediate behavior.

At much earlier times, however, the relevant structure is instead the formation of a giant connected component within the CCN. For an Erd\H{o}s--R\'enyi random graph, a giant component first appears when the mean vertex degree becomes of order unity~\cite{newman2018networks}. The CCN of an equilibrium hard-sphere fluid exhibits closely related behavior: as collisions accumulate, a macroscopic fraction of the particles rapidly becomes incorporated into a single connected component. The emergence of a giant component in similarly-defined collision networks has previously been observed in simulations of dilute systems of elastically colliding particles~\cite{gabrielov2008statistical,mcfadden2010universality} and investigated theoretically within the framework of kinetic theory~\cite{patterson2016kinetic}. Related collision networks have also been investigated in the context of dissipative granular gases~\cite{alvarezhamelin2007dynamical}. The formation of a giant component motivates the definition of a characteristic connectivity timescale. In practice, rather than using the point at which the mean vertex degree equals one, which is noisy due to finite size effects, we characterize this process by \(t_{1/2}\), the time at which the largest connected component contains one half of the particles in the system.

This timescale \(t_{1/2}\) has a simple physical interpretation. Before a macroscopic collision network has formed, large portions of the system remain mutually causally disconnected, even at the level of accumulated interactions, and so no momentum or energy can possibly be exchanged between these subsystems. The formation of a giant component within the CCN is therefore a necessary, though not sufficient, precondition for a system to globally relax to equilibrium from a non-equilibrium initial state. The onset of causal (i.e., collisional) connectivity in a system need not coincide with thermal equilibration: information may have had the opportunity to propagate through an interacting system long before local velocity distributions, collision rates, or structural degrees of freedom have relaxed. The separation of these timescales is one of the central questions considered here.

First, we characterize the properties of the CCN in the case of thermal equilibrium in HS systems in various regimes. Next, to explore the distinction between the onset of collision connectivity and that of thermal equilibrium, we study spatially inhomogeneous nonequilibrium initial conditions in which particle speeds inside or outside a spherical region are enhanced relative to the rest of the system, followed by a uniform rescaling that holds the total energy fixed. These perturbations strongly modify the growth of the giant component. Nevertheless, the collision rate remains far from its equilibrium behavior for considerably longer times, demonstrating a clear separation between the establishment of extensive collision connectivity and thermal relaxation.

We finally extend this analysis to dense glassy hard sphere systems. Despite the strong caging~\cite{charbonneau2017glass} and slow structural dynamics~\cite{kafker2025nonequilibrium,berthier2011theoretical} characteristic of these systems, the rescaled growth of the giant component is very similar to that observed in fluids. This indicates that giant-component formation is controlled predominantly by the first few collisions experienced by each particle and is consequently much less sensitive to features of the system such as the structural regime than later-time properties of the CCN. At longer times, by contrast, the accumulation of new collision partners reflects the strong restrictions imposed by crystalline order or glassy caging.

Taken together, these results suggest a hierarchy of dynamical information encoded in the cumulative collision network: early-time giant-component formation characterizes the establishment of extensive interaction connectivity, thermal observables relax on longer timescales, and the late-time network retains information about the structural phase and particle caging. The CCN therefore provides a common framework in which these otherwise distinct dynamical processes can be compared.

The CCN has the additional attractive feature that this kind of graph can be defined for any time-dependent system of mutually interacting constituents, which might include other particle systems or more general complex systems, and so the investigation framework developed here may be applicable beyond the systems considered here~\cite{kafker2025nonequilibrium}.

\section{Cumulative Collision Networks and Simulation Protocol}\label{sec:proto}

\subsection{Cumulative Collision Networks}

We consider systems of $N=4096$ identical hard spheres evolving through event-driven molecular dynamics~\cite{alder1959studies1,smallenburg2022efficient} in three spatial dimensions with periodic boundary conditions. We employ reduced units in which the particle mass \(m\), radius \(R_\textrm{sph}\), and root-mean-square speed \(v_{\mathrm{rms}}\) are unity. The conserved total kinetic energy is consequently \(E=N/2=2048\), and time is measured in units of \(R_\textrm{sph}/v_{\mathrm{rms}}\). The density is characterized by the packing fraction

\begin{gather}
    \phi = N\cdot\frac{4\pi R_\mathrm{sph}^3/3}{L^3},
\end{gather}
where $L$ is the side length of the cubic simulation box. 

For a trajectory beginning at \(t=0\), we define the cumulative collision network (CCN) by associating one vertex with each particle and adding an undirected edge between particles \(i\) and \(j\) if those particles have collided at least once during the interval \([0,t]\). In other words, the adjacency matrix of the CCN is 

\begin{gather}
M_{ij}(t)=
\begin{cases}
1 \text{ if } i \text{ and } j \text{ have collided by time } t \\
0 \text{ otherwise.}
\end{cases}
\end{gather}
Because edges are retained after they are formed, the CCN grows monotonically in time. It can therefore be regarded as a time-dependent analog of the contact networks commonly used to characterize static sphere packings~\cite{van2009jamming,torquato2010jammed}. The connected components of the CCN are known in the kinetic theory literature as Bogolyubov clusters~\cite{patterson2016kinetic}. \footnote{The authors were pleasantly surprised to encounter Bogoliubov's name in this context, having previously been familiar with his foundational contributions to the theory of fermionic superfluidity~\cite{ring1980nuclear,bulgac2019time,kafker2026tour}.}

The CCN should be distinguished from the event-level causal graph introduced in Ref.~\cite{kafker2025nonequilibrium}. In the latter, collision events form the vertices of a directed acyclic graph, whereas the CCN defined here uses particles as vertices and records whether each pair has interacted by time \(t\). The CCN therefore sacrifices detailed temporal ordering in exchange for a substantially simpler particle-level network amenable to standard connectivity and random-graph analysis.

The vertex degree of particle $i$, 
\begin{gather}
    \delta_i(t)=\sum_jM_{ij}(t)
\end{gather}
is the number of distinct particles with which particle \(i\) has collided up to time \(t\). Note that \(\delta_i(t)\) counts unique collision partners, rather than the total number of collisions experienced by a particle. This distinction becomes important at high density, where repeated collisions with the same neighbors may be common. The corresponding system-averaged degree is

\begin{gather}
    \langle \delta(t) \rangle = \frac{1}{N}\sum_i\delta_i(t).
\end{gather}

We denote the number of particles in the largest connected component of the CCN by \(N_{\mathrm{GC}}(t)\), and define

\begin{gather}
    S(t)=\frac{N_{GC}(t)}{N}.
    \label{eq:St}
\end{gather}
Thus \(S\) gives the fraction of particles contained in the giant component. In an Erd\H{o}s--R\'enyi random graph, the emergence of a giant component occurs when the mean degree $\langle \delta \rangle=1$~\cite{newman2018networks}, providing a useful reference point for the collision networks considered here. In a hard-sphere fluid this occurs on roughly the scale of the first collision per particle and is consequently closely related to the mean free time~\cite{hansen2013theory,mulero2008theory}. For most of the analysis below, however, we instead employ the more robust finite-system measure $t_{1/2}$, defined according to

\begin{gather}
    S(t_{1/2})\equiv1/2.
\end{gather}
That is, \(t_{1/2}\) is the time at which half of the particles belong to the largest connected component. Unlike the criterion \(\langle\delta\rangle=1\), \(t_{1/2}\) remains straightforward to identify in fluid, crystalline, glassy, equilibrium, and nonequilibrium systems. Except where explicitly stated otherwise, \(t_{1/2}\) is therefore used as the characteristic CCN connectivity timescale throughout this work. 

It is also useful to define the instantaneous fraction of all possible CCN edges that have been realized,

\begin{gather}
    p_\text{CCN}(t)=\frac{N_\text{edge}(t)}{N(N-1)/2}=\frac{\langle\delta(t)\rangle}{N-1}.
\end{gather}
This provides a direct quantity with which the CCN can be compared to an Erd\H{o}s--R\'enyi graph having connection probability \(p\), without assuming any particular relationship between physical time and random-graph edge probability.

\subsection{Preparation of Initial Configurations}\label{sec:prep}
We investigate hard-sphere configurations in fluid, crystalline, and glassy regimes. Configurations in the fluid regime are obtained by placing particles randomly in a simulation box, resolving pairwise overlaps, and time evolving for short time thereafter. Glassy configurations must be produced with more care, and in this study we use the Lubachevsky-Stillinger~\cite{lubachevsky1990geometric,nearlyjammed} (LS) compression procedure, in which the sphere diameter $D=2R_\mathrm{sph}$ is increased linearly with time at a prescribed rate until the desired packing fraction is reached. Unless otherwise specified, the glassy states considered here are prepared using compression rate \(\gamma\equiv dD/dt=0.1\). Crystalline states are initialized from a face-centered-cubic configuration and subsequently evolved with the event-driven dynamics before measurements are performed. The initial instant \(t=0\) used in constructing the CCN corresponds to the beginning of the trajectory being analyzed; collision history prior to this point is not retained. Thus every CCN begins as \(N\) isolated vertices,

\begin{gather}
   M_{ij}(0)=0,
\end{gather}
even when the underlying hard-sphere configuration itself has previously been equilibrated.

\subsection{Spatial Kinetic Energy Perturbations}\label{sec:KEpert}
To study the relation between collision connectivity and relaxation toward equilibrium, we prepare spatially inhomogeneous nonequilibrium states by redistributing kinetic energy within the system while leaving the particle configuration, packing fraction, and total energy unchanged. This provides a particularly clean perturbation of a hard-sphere system: the initial structural state is held fixed, while only the spatial distribution of particle speeds is modified. The subsequent dynamics therefore directly probe how a prescribed kinetic-energy inhomogeneity propagates through the many-body system and is ultimately erased by collisions. Unless otherwise stated, all results correspond to averages over ten initial structural configurations, both for the equilibrium and non-equilibrium results presented.

We define a spherical region of radius \(R\leq L/2\) centered in the periodic simulation box and consider two complementary perturbation protocols. In the ``hot-core'' protocol, the speeds of particles initially located inside the sphere are multiplied by a factor of 10 relative to those outside. In the ``cold-core'' protocol, this velocity contrast is reversed, so that particles outside the central sphere initially move 10 times faster than those within it. In both cases, all particle velocities are subsequently multiplied by a common normalization factor chosen so that the total kinetic energy is restored to its original value, \(E=2048\). Thus the two protocols redistribute energy spatially without adding energy to or removing energy from the isolated system. 

More explicitly, we begin with a system of particles with its velocity distribution $\{\textbf{v}_i\}_i$ prepared at equilibrium. If \(a_i\) denotes the initial speed multiplier applied to particle \(i\), the perturbed velocities may be written as

\begin{gather}
    \textbf{v}_i'=\mathcal{N}a_i\textbf{v}_i
\end{gather}
where 

\begin{gather}
    a_i=
    \begin{cases}
        10, & r_i<R, \\
        1, & r_i>R,
    \end{cases}
\end{gather}
for the hot-core protocol, and with the assignments interchanged for the cold-core protocol. The common factor $\mathcal{N}$ is chosen such that

\begin{gather}
    \sum_i\frac{1}{2}m\textbf{v}_i'^2=\sum_i\frac{1}{2}m\textbf{v}_i^2.
\end{gather}

The labels ``hot'' and ``cold'' are used here only to describe the relative initial kinetic energy content of the central region; the perturbed states are strongly non-equilibrium and need not possess a well-defined local thermodynamic temperature. 

These perturbations are useful for several reasons. First, they constitute a controlled nonequilibrium preparation in which a known spatial disturbance is imposed and its subsequent propagation and relaxation can be followed in time, in the spirit of quench or response experiments. The perturbation is deliberately large, so no assumption of linear response is made. Related investigations of the propagation of localized disturbances in hard-sphere systems can be found in Refs.~\cite{collisioncascade,kafker2025nonequilibrium}. Second, because the particle positions are initially unchanged, the evolution of the CCN can be compared directly with that of conventional dynamical observables, such as the collision rate, without simultaneously modifying the initial structural state. This allows the timescale for the establishment of extensive collision connectivity to be distinguished from the generally longer timescale required for thermal relaxation.

The spherical geometry also introduces a simple tunable length scale parameter through the ratio \(R/L\). By varying \(R\), the perturbation can range from a localized energetic region embedded in a comparatively slow background to a perturbation involving a macroscopic fraction of the system. 
The complementary hot-core and cold-core protocols further allow us to investigate how the spatial arrangement of kinetic energy influences the subsequent dynamics, even when the total energy is held fixed.

In particular, a compact energetic core embedded in a slow exterior is not dynamically equivalent, in general, to a slow core surrounded by an energetic exterior, as we will show below.

Finally, the same perturbation protocol can be applied without modification in fluid and glassy states. This makes it possible to separate dynamical features associated primarily with the first few collisions from those controlled by long-time structural relaxation, and, in the glassy regime, to examine how relaxation of the imposed spatial kinetic-energy inhomogeneity proceeds against a background of slow structural dynamics. As shown below, the response of the CCN giant component is remarkably similar in these two regimes despite their very different long-time dynamics, providing evidence that giant-component formation primarily probes short-time collision kinetics rather than structural relaxation.

\section{Collision Connectivity in Equilibrium Hard-Sphere Systems}\label{sec:eq}

We begin by characterizing the dynamics of the CCN under equilibrium conditions. Two distinct aspects of its evolution are useful to separate. At long times, the network records the set of distinct collision partners encountered by each particle and therefore retains information about the structural state/phase of the hard sphere system. At much earlier times, by contrast, the dominant feature is the rapid formation of a giant connected component. As we show below, these two regimes probe rather different aspects of the dynamics.

\subsection{Late-Time Network Structure}
\begin{figure}[!htbp]
    \centering
    \includegraphics[width=1.0\columnwidth]{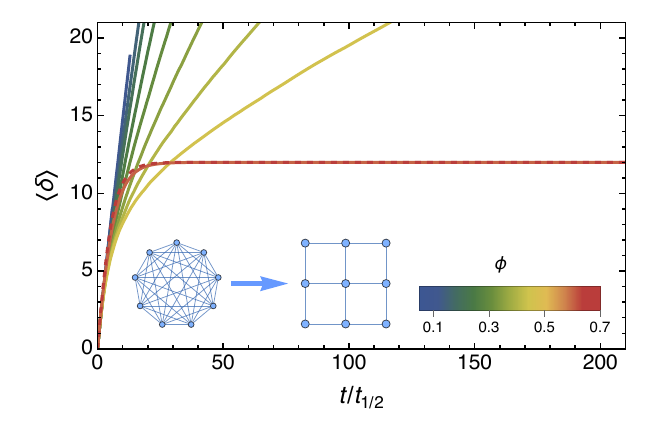}
    
       \caption{Average CCN vertex degree as a function of time for
hard-sphere systems prepared in different structural regimes,
with time normalized by the connectivity time \(t_{1/2}\).
The blue-green curves correspond to fluid states with packing
fractions \(\phi \leq 0.45\) in increments of 0.05, while the
orange-red curves correspond to crystalline states with
\(\phi = 0.6\) (solid) and \(0.7\) (dashed). In fluid states,
the number of distinct collision partners continues to
increase, whereas dense crystalline states approach the
FCC coordination number, \(\langle\delta\rangle \simeq 12\).
The late-time CCN therefore retains information about the
structural state of the system, as illustrated schematically
in the inset.\label{fig:vertexdegree}}
\end{figure}

The simplest CCN observable is the vertex degree \(\delta_i(t)\), which counts the number of distinct collision partners encountered by particle \(i\) up to time \(t\). Its long-time behavior differs strongly between physical regimes, see Fig.~\ref{fig:vertexdegree}.

In a fluid, particles continually exchange neighbors and encounter new particles, so the cumulative degree continues to grow with time. In the ideal long-time limit of an ergodic finite fluid, every particle may eventually collide with every other particle and the CCN approaches a complete graph, with \(\delta_i\rightarrow N-1\). In a dense crystalline state, by contrast, particles remain localized about lattice sites and repeatedly collide with a restricted set of neighboring particles. The cumulative degree therefore remains of order unity and, for the dense FCC states considered here, approaches the local coordination number of 12. The contrast is visible directly in Fig.~\ref{fig:vertexdegree}, where fluidlike systems continue to accumulate new collision partners while crystalline configurations saturate at a small degree.

The CCN therefore provides a simple network representation of the difference between free motion and structurally constrained particle motion. In a fluid, the collision neighborhood of a particle continually changes, whereas in a crystal it becomes effectively fixed. Glassy systems, discussed in Sec.~\ref{sec:glass}, occupy an intermediate and substantially more heterogeneous regime in which particles are locally caged but can occasionally acquire new collision partners through structural rearrangements.

\subsection{Giant-Component Formation}
The long-time evolution of the CCN is strongly phase dependent, but a different and more generic behavior appears at early times. Beginning from \(N\) isolated vertices at \(t=0\), collisions progressively add edges to the CCN until a connected component containing a macroscopic fraction of the system emerges. We characterize this process through $S(t)$, see Eq.~\eqref{eq:St}.

\begin{figure}[!htbp]
    \centering
    \includegraphics[width=1.0\columnwidth]{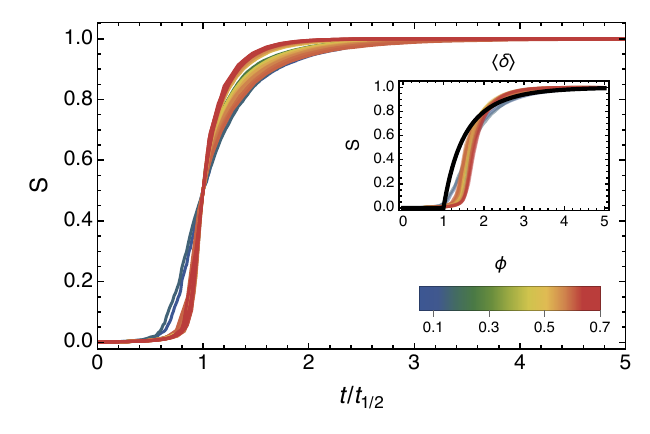}
    \caption{Growth of the largest connected component of the
CCN in equilibrium fluid and crystalline hard-sphere systems. The fraction
\(S=N_{\rm GC}/N\) is plotted against time normalized by
the characteristic connectivity time \(t_{1/2}\).
The inset shows \(S\) as a function of the average vertex
degree \(\langle\delta\rangle\), allowing direct comparison
with the analytical result for ER random graphs, see Eq.~\eqref{eq:ERS}
(black curve).\label{fig:Svst}}
\end{figure}

A useful reference is the Erd\H{o}s--R\'enyi random graph~\cite{newman2018networks}. For a graph in which each possible edge is independently occupied with probability \(p\), the mean vertex degree is

\begin{gather}
    \langle \delta \rangle=(N-1)p,
\end{gather}
and in the large-\(N\) limit a giant component appears at the threshold \(\langle \delta\rangle =1\). Above this threshold, the giant-component fraction satisfies the self-consistency condition

\begin{gather}
    S=1-e^{-\langle \delta \rangle S}.\label{eq:ERS}
\end{gather}
In the case of the CCN, both the average vertex degree
\(\langle\delta(t)\rangle\) and the giant-component fraction
\(S(t)\) evolve as functions of time. We can therefore
study the growth of the giant component either as a
function of time or parametrically as a function of the
average vertex degree. The CCN of a hard-sphere system
is not an Erd\H{o}s--R\'enyi random graph: the formation
of edges is constrained by particle positions and
dynamics, and edges are consequently not statistically
independent. Nevertheless, as shown in the inset of
Fig.~\ref{fig:Svst}, the growth of the giant component exhibits
qualitatively similar behavior.

The main panel of Fig.~\ref{fig:Svst} shows \(S(t)\) with time
normalized by the characteristic connectivity time
\(t_{1/2}\). Despite the considerable variation in
packing fraction, the resulting curves exhibit an
approximately common growth profile. This suggests that
the formation of the giant component is governed
predominantly by the acquisition of the first few
collision partners, rather than by the long-time
structural dynamics of the system.

These results expose two distinct dynamical regimes within the same network representation. The late-time CCN retains detailed information about the structural constraints imposed by the physical phase, whereas giant-component formation occurs after only a small number of collisions per particle and exhibits substantially more generic behavior. The latter therefore defines a natural early-time connectivity scale. We next ask how this connectivity process is modified when the system is prepared far from thermal equilibrium, and how its timescale compares with the subsequent relaxation of conventional dynamical observables.

\section{Non-Equilibrium Dynamics Following Spatial Kinetic Energy Perturbations}\label{sec:noneq}

Having characterized the equilibrium evolution of the CCN, we now ask how its dynamics are modified when the hard-sphere system is driven far from equilibrium. We focus initially on the fluid regime and use the spatial kinetic-energy perturbations defined in Sec.~\ref{sec:KEpert}. These preparations are particularly useful because the particle configuration, packing fraction, and total energy are left unchanged; only the initial spatial distribution of kinetic energy is modified. The subsequent dynamics can therefore be viewed as the response of a fixed many-body configuration to a controlled, spatially localized disturbance.

Our primary question is whether the establishment of extensive interaction connectivity, as measured by the growth of the CCN giant component, occurs on the same timescale as relaxation of the imposed kinetic-energy inhomogeneity. As discussed above, formation of a macroscopic connected component removes a necessary obstruction to global relaxation: a substantial fraction of the system has by then become causally connected through the accumulated history of collisions. There is, however, no necessary reason for this connectivity timescale to coincide with the stronger condition of thermal equilibration.

\subsection{Giant Component Growth Far From Equilibrium}

\begin{figure}[!htbp]
    \centering
    \includegraphics[width=1.0\columnwidth]{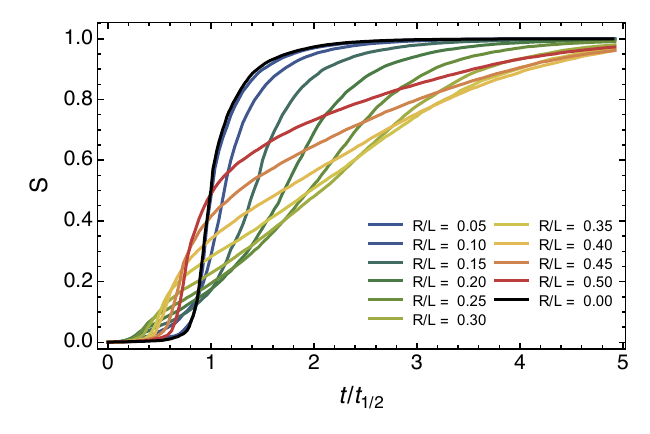}
    \includegraphics[width=1.0\columnwidth]{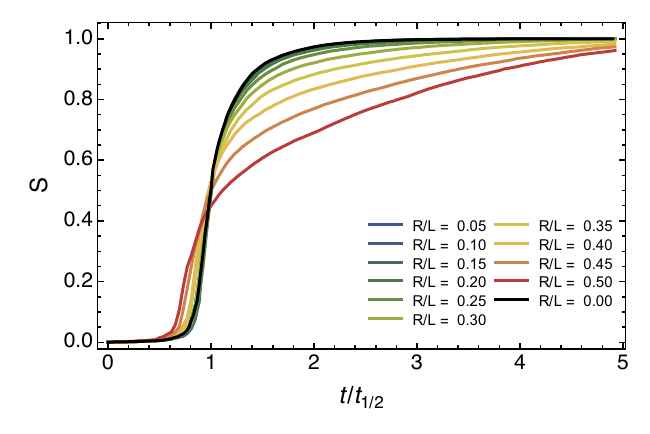}
    \caption{Growth of the largest CCN component following spatial kinetic-energy perturbations in the fluid regime at packing fraction $\phi=0.25$. Top: hot-core protocol. Bottom: cold-core protocol. In all cases the total energy is held fixed. Time is normalized by the equilibrium value \(t_{1/2}^{\rm eq}\) at the same packing fraction; the nonequilibrium curves are not separately rescaled. The figure therefore displays both changes in the timescale of giant-component formation and changes in its growth profile. Relative to equilibrium, the perturbations generally produce a two-stage evolution consisting of rapid initial growth followed by slower incorporation of the remaining particles.}
    \label{fig:SvstNoneq}
\end{figure}

Fig.~\ref{fig:SvstNoneq} shows the growth of the giant component of the CCN following hot-core and cold-core perturbations for several values of the perturbation radius \(R\) for a fluid prepared at density $\phi=0.25$, averaged over ten trials. The equilibrium result is shown for comparison. Throughout the nonequilibrium analysis, time is measured in units of the \textit{equilibrium} giant-component formation time \(t_{1/2}^{\rm eq}\), defined by

\begin{gather}
    S_\text{eq}(t_{1/2}^\text{eq})=1/2.
\end{gather}

Importantly, the perturbed trajectories are not independently rescaled by their own giant-component formation times. Consequently, departures from the equilibrium curve reflect both changes in the characteristic timescale for formation of an extensive collision network and changes in the shape of the growth process itself.

\begin{figure}[!htbp]
    \centering
    \includegraphics[width=1.0\columnwidth]{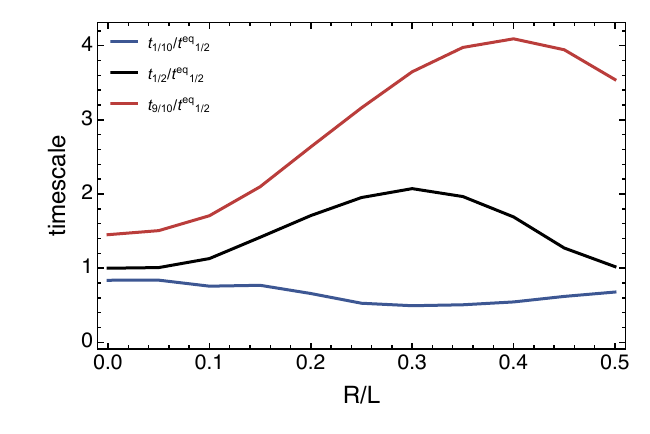}
    \caption{Characteristic timescales for the growth of the CCN giant component following hot-core perturbations in the fluid regime at density $\phi=0.25$, as a function of the perturbation radius $R/L$. The times $t_{1/10}$, $t_{1/2}$, and $t_{9/10}$ at which the largest connected component contains 10\%, 50\%, and 90\% of the particles, respectively, are normalized by the equilibrium connectivity time $t_{1/2}^{\rm eq}$. The perturbation can accelerate the early stages of giant-component formation while substantially delaying the incorporation of the remaining particles.
     \label{fig:timescales}}
\end{figure}

The nonequilibrium perturbations produce substantial departures from the equilibrium behavior. In particular, giant-component growth develops a pronounced two-stage character. A large connected component can be assembled rapidly at early times, while incorporation of the remaining particles proceeds considerably more slowly. This behavior is especially apparent for the hot-core perturbation: the initially fast central population collides rapidly and begins constructing an extensive interaction network, whereas particles in the relatively cold exterior are incorporated much more gradually. The result is an initially rapid growth of \(S(t)\) followed by a long tail toward complete participation in the giant component. 

The separation between the early and late stages of
giant-component growth is illustrated more quantitatively
in Fig.~\ref{fig:timescales}. The three characteristic
timescales \(t_{1/10}\), \(t_{1/2}\), and \(t_{9/10}\)
exhibit markedly different dependencies on the perturbation
radius \(R/L\). While the initial formation of a connected
component containing 10\% of the particles is accelerated
by the perturbation, the incorporation of 50\% and 90\%
of the particles is generally delayed. The latter two
timescales exhibit a pronounced nonmonotonic dependence
on \(R/L\), attaining their maxima at approximately
\(R/L=0.3\) and \(R/L=0.4\), respectively. Thus, a spatial
redistribution of kinetic energy can have competing
effects on different stages of the establishment of
extensive interaction connectivity.

The complementary cold-core perturbations produce distinct giant-component dynamics, reflecting the reversed spatial distribution of kinetic energy. Because all curves are shown on the common equilibrium timescale \(t_{1/2}^{\rm eq}\), Fig.~\ref{fig:SvstNoneq} also reveals directly whether a given perturbation accelerates or delays the point at which half of the particles belong to the largest component. The hot-core and cold-core protocols therefore probe not only the response of the network to a spatial kinetic-energy inhomogeneity, but also the role played by the geometry of that inhomogeneity. 

\subsection{Giant Component Formation and Thermal Relaxation Occur on Different Timescales}

To determine how the CCN connectivity timescale compares with the actual relaxation of the non-equilibrium state, we consider the average single-particle collision rate \(\langle\Gamma(t)\rangle\). The collision rate provides an independent dynamical measure of the state of the hard-sphere system and is closely connected to its collisional pressure~\cite{hoover1967studies,kafker2025nonequilibrium}. For presentation, it is useful to consider the normalized deviation

\begin{gather}
    \Delta \Gamma(t)\equiv\frac{\langle\Gamma(t)\rangle}{\langle\Gamma_\text{eq}\rangle}-1,
\end{gather}
which vanishes when the equilibrium collision rate has been recovered.

\begin{figure}[!htbp]
    \centering
    \includegraphics[width=1.0\columnwidth]{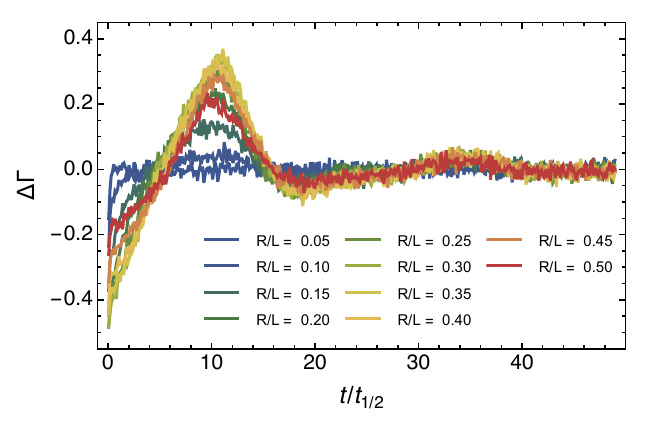}
    \includegraphics[width=1.0\columnwidth]{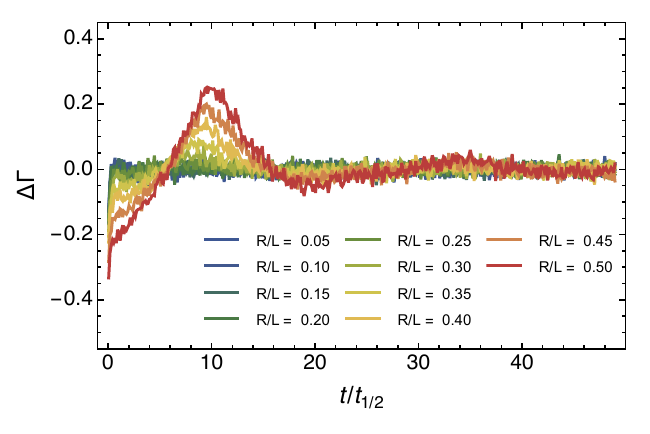}
    \caption{Relaxation of the average single-particle collision rate following hot-core (top) and cold-core (bottom) perturbations for HS fluids at density $\phi=0.25$. The quantity \(\langle\Gamma(t)\rangle/\langle\Gamma_{\mathrm{eq}}\rangle-1\) measures the deviation from the equilibrium collision rate. Significant nonequilibrium behavior persists for times far exceeding \(t_{1/2}^\text{eq}\), demonstrating a clear separation between giant-component formation in the CCN and thermal relaxation.}
\label{fig:CollisionRate}
\end{figure}

Fig.~\ref{fig:CollisionRate} shows that relaxation of this observable occurs on a substantially longer timescale than giant-component formation. For both hot-core and cold-core perturbations, significant deviations from the equilibrium collision rate persist for times greatly exceeding \(t_{1/2}^\text{eq}\), and arguably has not fully stabilized even by \(30\,t_{1/2}^\text{eq}\). Thus by the time half the system belongs to a single CCN component—and even well after the giant component has incorporated essentially all of the particles—the underlying velocity dynamics can remain strongly non-equilibrium.

This separation of timescales is the central physical distinction exposed by the perturbation experiment. The formation of an extensive collision network is an early connectivity process, requiring only a small number of collisions per particle. Thermal relaxation is a stronger condition: energy initially concentrated preferentially in one spatial region must be redistributed through many subsequent collisions until the system loses memory of the imposed kinetic-energy profile. The connectivity time \(t_{1/2}\) therefore provides a lower dynamical scale associated with the possibility of system-wide interaction, rather than a relaxation time in the usual thermodynamic sense.

\subsection{Non-Equilibrium Structure of the Cumulative Collision Network}

\begin{figure*}[!htbp]
    \centering
    \includegraphics[width=0.95\textwidth]{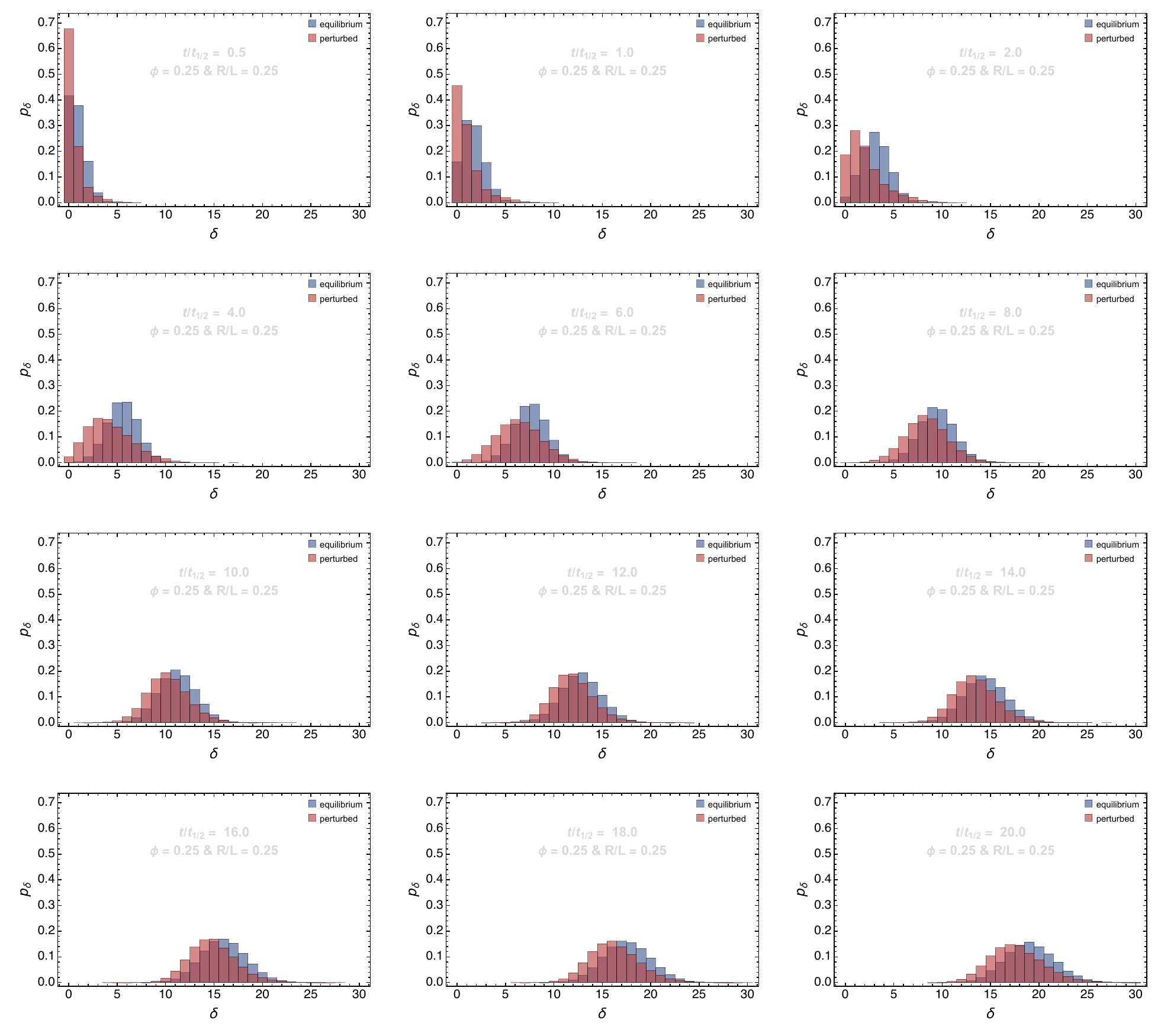}
    \caption{CCN vertex-degree distributions following a
hot-core perturbation (red), compared with those of
the corresponding unperturbed system (blue), at
\(\phi = 0.25\) and \(R/L = 0.25\).
The perturbation initially produces an enhanced
population of particles with small vertex degree.
At later times, the distributions become more
similar, although the perturbed distribution remains
shifted toward lower vertex degrees, reflecting the
slower accumulation of distinct collision partners
following the perturbation.\label{fig:DegreeDist}}    
\end{figure*}

The distinction between connectivity and relaxation can also be seen within the CCN itself. The giant-component fraction \(S(t)\) is a coarse observable: once a particle has joined the largest component, \(S\) contains little information about how frequently that particle collides or how many distinct collision partners it subsequently encounters. The full vertex-degree distribution retains considerably more information.

Fig.~\ref{fig:DegreeDist} shows the evolution of the CCN degree distribution
following a hot-core perturbation. At early times, the
perturbation produces an enhanced population of particles
with small vertex degree, reflecting the initially slow
population acquiring collision partners only gradually.
At later times, the perturbed and unperturbed distributions
become increasingly similar, although the former remains
shifted toward lower vertex degrees throughout the time
interval considered. The persistence of these differences
may be associated in part with the propagation of
compression waves through the system, as discussed in
Ref.~\cite{kafker2025nonequilibrium}, and suggested by the oscillatory behavior of
the collision rate in Fig.~\ref{fig:CollisionRate}.  Moreover, since the vertex degree is a cumulative
quantity, its distribution can retain a memory of the
initial nonequilibrium dynamics even after instantaneous
observables have recovered their equilibrium values. For comparison, the equilibrium vertex degree distribution closely matches that of an ER random graph with the same mean vertex degree, i.e., with connection probability $p_\text{CCN}(t)$.

The different CCN observables therefore encode a hierarchy of dynamical information. Giant-component formation detects the rapid establishment of extensive interaction connectivity, whereas the degree distribution remains sensitive to how collision histories are distributed among individual particles after this connectivity has already been achieved. In this sense, the CCN does not possess a single dynamical timescale: coarse global connectivity is established first, while finer information contained in the network continues to evolve as the kinetic-energy inhomogeneity relaxes.

The fluid results therefore reveal a clear hierarchy of timescales: extensive CCN connectivity forms rapidly, while kinetic relaxation and the detailed evolution of collision histories continue for substantially longer times. An important question is whether this separation survives in a glassy state, where particles are strongly caged and structural relaxation introduces a much longer intrinsic dynamical timescale. We turn to this regime next.

\section{Interaction Connectivity and Glassy Hard Sphere Dynamics}\label{sec:glass}
The fluid results of Sec.~\ref{sec:noneq} reveal a clear separation between the rapid formation of an extensive collision network and the slower relaxation of the underlying nonequilibrium state. We now ask how this picture changes in a glassy hard-sphere system, where particles are strongly caged by their neighbors and structural relaxation occurs on much longer timescales~\cite{berthier2011theoretical,charbonneau2017glass,kafker2025nonequilibrium}.

Glassy states provide a useful test of what information is actually contained in the different stages of CCN evolution. At short times, particles undergo repeated local collisions within their cages. At longer times, changes in the local environment require increasingly rare collective rearrangements. The CCN therefore probes two very different aspects of glassy dynamics: the initial establishment of interaction connectivity and the subsequent accumulation of new collision partners under strong structural constraints. The glassy configurations considered here are prepared using the Lubachevsky-Stillinger procedure with compression rate \(\gamma=0.1\), as described in Sec.~\ref{sec:prep}.

\subsection{Giant-component formation in the glassy regime}
\begin{figure}[!htbp]
    \centering
    \includegraphics[width=0.95\columnwidth]{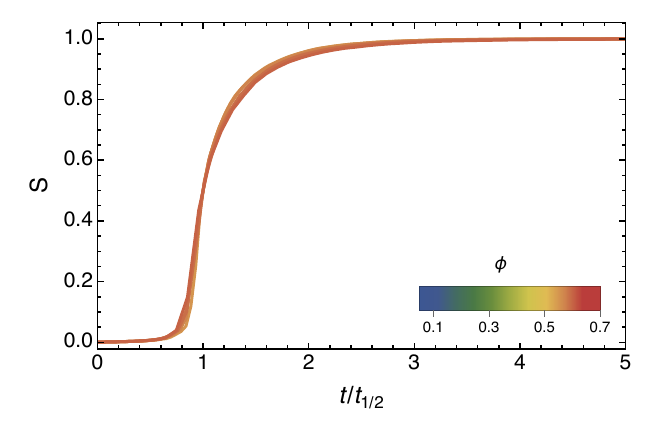}

    \caption{
    Giant-component formation in glassy hard-sphere systems at several packing fractions. At each density, time is normalized by the corresponding connectivity time \(t_{1/2}\). The resulting curves exhibit a nearly common growth profile despite the increasingly strong caging and slow structural dynamics at high density. This indicates that giant-component formation is controlled predominantly by the first few collision partners encountered by each particle.\label{fig:SvsTglass}}

\end{figure}

We first consider giant-component formation for the case of a hard sphere glass prepared according to the Lubachevsky-Stillinger procedure with compression rate $\gamma=0.1$. Fig.~\ref{fig:SvsTglass} shows \(S(t)\) for glassy systems over a range of packing fractions, with time normalized separately at each density by the corresponding value of \(t_{1/2}\). Crucially, this is not an equilibrium value $t_{1/2}^\mathrm{eq}$ as in the case of HS fluids considered above. For these glassy systems of hard spheres, just as with physical glasses, their structure and dynamics depend on their preparation history~\cite{torquato2010jammed,berthier2011theoretical}. In the case considered here, following LS compression, the spheres are subsequently evolved using EDMD. The system is kinetically trapped in a metastable disordered configuration, despite the thermodynamic preference for crystalline order at these high packing fractions. For glassy hard sphere systems then, the value of $t_{1/2}$ should be understood relative to this rapidly compressed initial condition, rather than as a property of true thermal equilibrium.

Nevertheless, despite the large variation in density and the increasingly restrictive cages encountered by the particles, the curves collapse onto a nearly common growth profile.

This result reinforces the interpretation developed in Sec.~\ref{sec:eq}. Giant-component formation occurs after only the first few distinct collision partners have been encountered and therefore probes a very early stage of the dynamics. The structural processes that distinguish a dense glass from an ordinary fluid—persistent caging, rare rearrangements, and slow structural relaxation—have not yet had sufficient time to dominate the evolution. Consequently, once the characteristic connectivity time is scaled out, the formation of the giant component is largely insensitive to the dramatic differences in long-time dynamics between the two regimes. This does not imply that the absolute connectivity timescale is independent of density or structure; rather, it indicates that the form of the giant-component growth process is substantially more generic than the later dynamics of the system, and is probably determined by a simple requirement that each particle collides with a few neighbors in its vicinity.

\subsection{Density and Spatial Structure Determine the Connectivity Timescale}

\begin{figure}[!htbp]
    \centering
    \includegraphics[width=1.0\columnwidth]{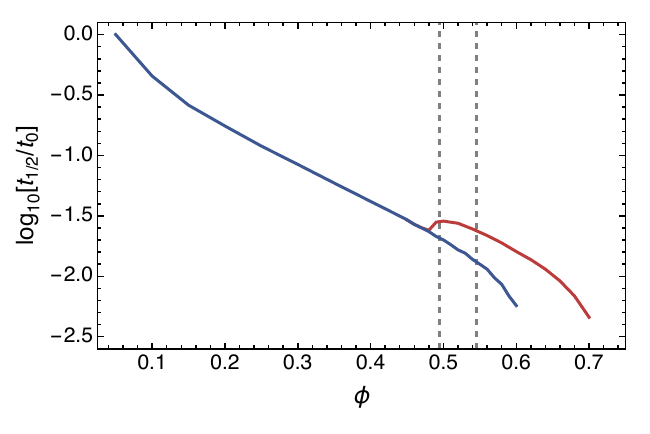}

    \caption{
    Dependence of the CCN connectivity time \(t_{1/2}\) on packing fraction. The characteristic connectivity time decreases approximately exponentially with increasing density. At high packing fractions, distinct crystalline (red) and glassy (blue) branches emerge, demonstrating that the absolute connectivity timescale depends on structural organization even though the scaled giant-component growth shown in Fig.~\ref{fig:SvsTglass} remains nearly unchanged. The bifurcation occurs near the freezing threshold $\phi=0.494$, which is consistent with the known phase transition behavior of monodisperse HS systems in three dimensions~\cite{royall2024colloidal,smallenburg2024}. In the units mentioned in Sec.~\ref{sec:proto}, $t_0=6.77$.  \label{fig:TvsPhi}}
\end{figure}

Although the scaled growth curves are nearly unchanged, the characteristic timescale \(t_{1/2}\) itself varies strongly with packing fraction. Fig.~\ref{fig:TvsPhi} shows this dependence across fluid, glassy, and crystalline configurations. At low and moderate densities the connectivity time decreases continuously (and approximately exponentially) as the packing fraction increases, reflecting the increasing frequency of particle collisions. At higher densities, the behavior becomes dependent on the manner in which the system is prepared, and distinct crystalline and glassy branches emerge.

The bifurcation is important because it shows that the CCN connectivity timescale is not determined by density alone. At the same global packing fraction, particle number, and energy, an ordered crystal and a disordered glass possess different local geometries and collision environments and consequently establish extensive CCN connectivity on different timescales. The onset of this separation near the fluid-crystal coexistence region is consistent with the emergence of structurally distinct states at high density.

Thus two pieces of information should be distinguished. The normalized giant-component profile \(S(t/t_{1/2})\) is remarkably insensitive to the phase of the hard-sphere system, whereas the dimensional timescale \(t_{1/2}\) retains information about density and structural organization. The CCN therefore separates a comparatively generic connectivity process from the physical timescale over which that process occurs.

\subsection{Kinetic Energy Perturbations in Glassy Hard-Sphere Systems}

We next apply the spatial kinetic-energy perturbations of Sec.~\ref{sec:KEpert} to glassy configurations. This experiment is particularly informative because the imposed kinetic-energy inhomogeneity must relax in a system whose particles are simultaneously subject to strong caging and intrinsically slow structural dynamics. It therefore provides a direct test of whether the nonequilibrium giant-component response observed in the fluid depends substantially on the underlying phase.

\begin{figure}[!htbp]
    \centering
    \includegraphics[width=1.0\columnwidth]{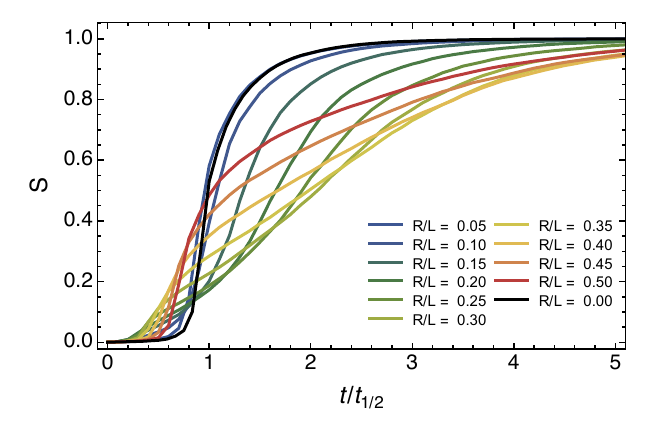}
    \includegraphics[width=1.0\columnwidth]{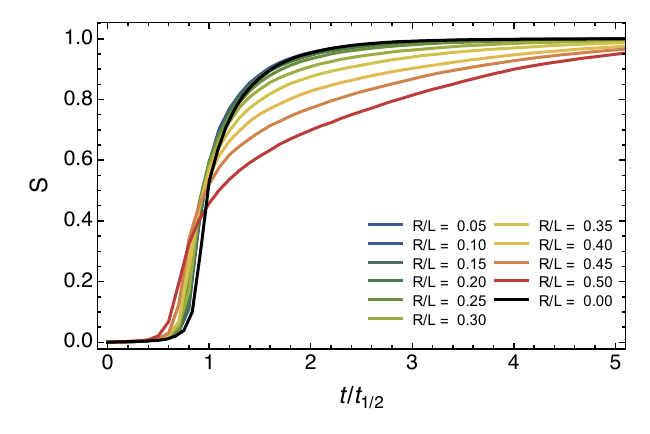}

    \caption{Giant-component growth following hot-core (top) and 
cold-core (bottom) kinetic-energy perturbations in a glassy 
hard-sphere system at packing fraction $\phi=0.60$ for several values of \(R/L\). Time is 
normalized by the unperturbed connectivity time 
\(t_{1/2}\) at the same packing fraction. Both 
perturbation protocols produce growth profiles qualitatively 
similar to those observed in the fluid regime, suggesting 
that the early CCN response is largely insensitive to the 
much slower structural dynamics of the glass.
\label{fig:SvsTHeatingGlass}}
    
\end{figure}

Fig.~\ref{fig:SvsTHeatingGlass} shows the growth of the giant component following hot-core and cold-core perturbations of different radii. As in the fluid calculations of Sec.~\ref{sec:noneq}, time is expressed in units of the value \(t_{1/2}\), see discussion above, at the same density rather than being independently normalized for each perturbed trajectory. The perturbation again produces a characteristic two-stage response: rapid initial growth of the largest component followed by a slower incorporation of the remaining particles.

The striking result is that the qualitative response is essentially the same as that observed in the fluid phase. Strong caging and slow structural relaxation therefore do not qualitatively reorganize the early CCN dynamics induced by the kinetic-energy perturbation. This provides further evidence that giant-component formation probes primarily the short-time collision kinetics of the system, before the dynamical distinctions associated with glassy structural relaxation become dominant.

\begin{figure}[!htbp]
    \centering
    \includegraphics[width=1.0\columnwidth]{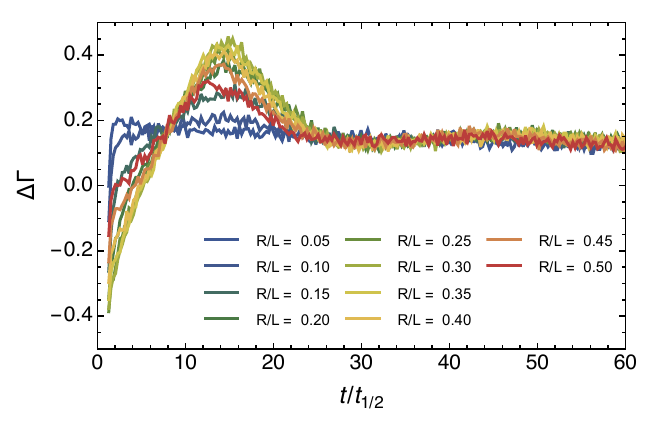}
    \includegraphics[width=1.0\columnwidth]{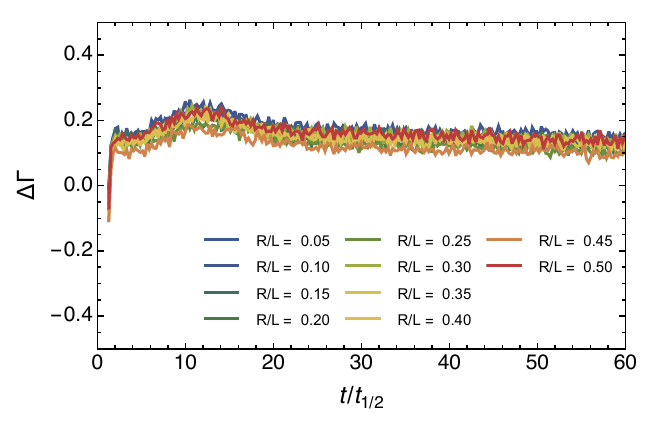}

    \caption{Evolution of the average single-particle collision rate following hot-core (top) and cold-core (bottom) kinetic-energy perturbations in a glassy hard-sphere system with packing fraction $\phi=0.60$, averaged over 10 LS initial conditions. The quantity shown is the deviation of the collision rate from the reference value of the corresponding unperturbed glassy system calculated at $t/t_{1/2}=1024$, see Eq.~\eqref{eq:DeltaGammaGlass}. As in the fluid regime, the collision rate exhibits substantial deviations on timescales much longer than that associated with giant-component formation.
    \label{fig:GlassySPCR}}
\end{figure}

Fig.~\ref{fig:GlassySPCR} shows the evolution of the average
single-particle collision rate following these
perturbations. Unlike in the fluid regime, the collision rate of the unperturbed glassy system itself evolves slowly with time. For the purposes of this comparison, we therefore normalize the perturbed trajectories using the collision rate of the corresponding unperturbed glassy system at the late time $t/t_{1/2}=1024$, which we denote by $\Gamma_{\gamma=0.1}^{\mathrm{glass}}$. Thus, we define
\begin{equation}
\Delta \Gamma^{\mathrm{glass}}(t)\equiv \Gamma(t)/\Gamma_{\gamma=0.1}^{\mathrm{glass}}-1.\label{eq:DeltaGammaGlass}
\end{equation}
We note, of course, that the choice of reference time is somewhat arbitrary, and that the collision rate continues to decrease very slowly over considerably longer timescales due to the glassy ``pressure leak''~\cite{nearlyjammed,kafker2025nonequilibrium}.

As in the fluid regime, the hot-core perturbations produce a pronounced peak in the collision rate, followed by a gradual decrease. A less pronounced peak is observed in the case of the cold-core perturbations. In both cases, the collision rate remains appreciably elevated relative to the reference value throughout the latter portion of the simulation, which we attribute at least in part to the pressure leak. Moreover, appreciable evolution of the collision rate continues long after essentially all of the particles have been incorporated into a single connected component. The separation between the timescales for establishing extensive collision connectivity and kinetic relaxation therefore persists in the glassy regime.

It is interesting to note that the prominent peak
in the collision rate occurs at somewhat later
normalized times in the glass than in the fluid, see Fig.~\ref{fig:CollisionRate}.
If this peak is indeed associated with the propagation
of a compression wave, as was argued in Ref.~\cite{kafker2025nonequilibrium}, then extensive collision
connectivity is established comparatively rapidly in
the glass relative to the timescale for the propagation
of such a disturbance. This may be a consequence of
the close proximity of the particles in the glassy
state.

It would be interesting in future investigations to
examine the relationship between the characteristic
timescale for establishing extensive collision
connectivity and the transport properties of the
underlying material~\cite{transportcoeffs}, particularly in the vicinity
of phase transitions and the onset of glassy dynamics.

At the same time, the glass introduces an additional hierarchy of timescales absent from the ordinary fluid. The kinetic-energy redistribution occurs against a background in which structural degrees of freedom can retain memory for much longer durations. The perturbation protocol therefore provides a framework in which short-time interaction connectivity, kinetic relaxation, and slow structural relaxation can in principle be examined within the same trajectory.

\subsection{Long Time CCN Dynamics and Caging}
\begin{figure}[!htbp]
    \centering
    \includegraphics[width=1.0\columnwidth]{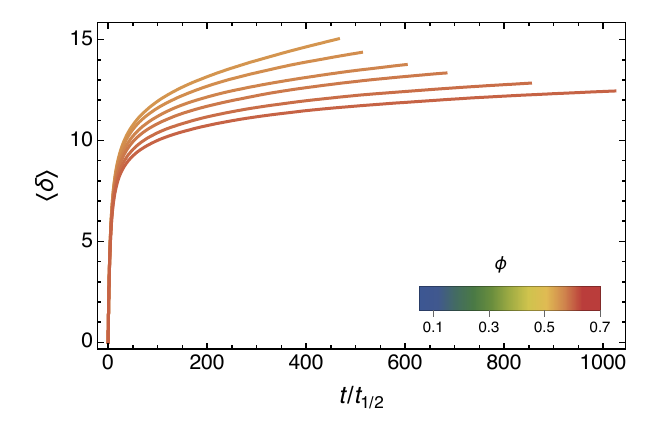}

    \caption{
    Average number of distinct collision partners \(\langle\delta(t)\rangle\) in unperturbed glassy hard-sphere systems at several packing fractions. Increasing density strongly suppresses the rate at which particles acquire new collision partners, reflecting the increasingly persistent local cages of the glassy state.
    \label{fig:DeltaVsTGlass}}
    
\end{figure}
The similarity between fluids and glasses at early times contrasts sharply with their later CCN evolution. Fig.~\ref{fig:DeltaVsTGlass} shows the average vertex degree \(\langle\delta(t)\rangle\) in glassy systems at several packing fractions. As the density increases, particles acquire new collision partners progressively more slowly. 

This behavior is the network signature of caging. A particle may undergo many collisions while remaining confined by essentially the same local neighborhood, so the total collision count can continue to grow rapidly even while the number of distinct collision partners changes only slowly. The CCN degree therefore provides a natural measure of the evolution of a particle's interaction neighborhood rather than merely its collision frequency.

The contrast with the early-time giant-component dynamics is important. Only a small number of partners per particle are required to assemble a macroscopic connected component, and this occurs before the constraints associated with long-lived cages become dominant. At later times, however, further growth of the CCN requires particles to encounter previously inaccessible neighbors and therefore becomes increasingly sensitive to the underlying structural dynamics. The same network construction consequently crosses over from probing generic short-time connectivity to probing phase-specific many-body motion.

\subsection{Single-Particle Collision Neighborhoods}

\begin{figure}[!htbp]
    \centering
    \includegraphics[width=1.0\columnwidth]{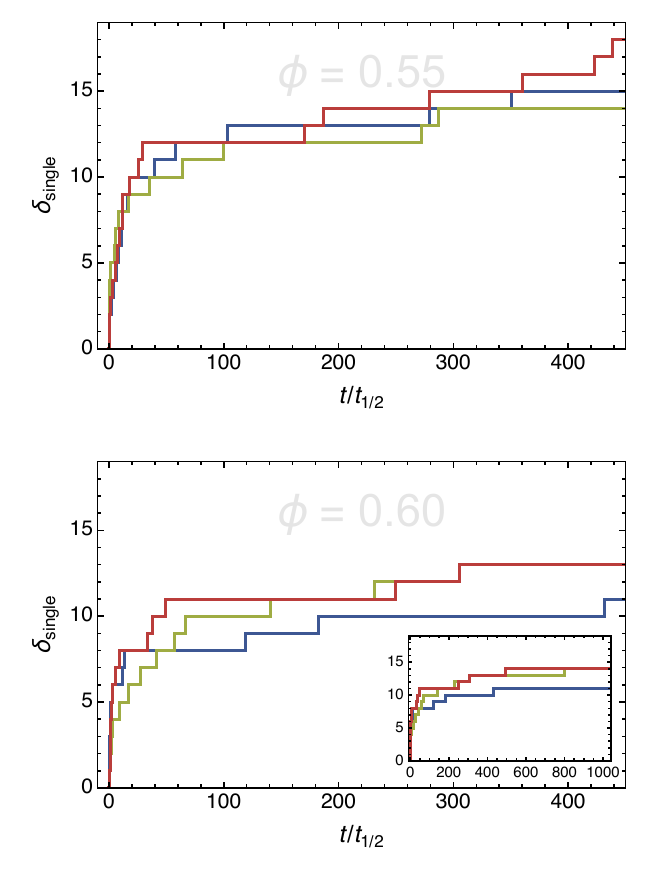}

    \caption{
    Representative single-particle CCN vertex degrees in glassy hard-sphere systems. Each upward step corresponds to the first collision with a new particle. New collision partners are acquired less frequently at higher packing fraction, reflecting increasingly persistent local cages. Jumps in $\delta_\text{single}$ are associated with collective fluctuations of the spheres, but alone are generally insufficient to identify cage escapes.
    \label{fig:DeltaSingle}}
    
\end{figure}

At the single-particle level, the cumulative degree \(\delta_i(t)\) evolves as a staircase: plateaus correspond to intervals during which a particle repeatedly collides within an existing neighborhood, while upward steps mark the encounter of a new collision partner. Representative trajectories are shown in Fig.~\ref{fig:DeltaSingle}. At higher packing fractions, new partners are encountered less frequently and long plateaus become increasingly common.

Changes in a particle's collision neighborhood are necessarily associated with motion of the surrounding cage, and so late-time increases of $\delta_i$ constitute a coarse probe of the many-body dynamics of the glass. They may therefore provide useful partial indicators of rare structural rearrangements, such as cage escapes. However, an increase in \(\delta_i\) alone is not sufficient to identify a cage escape: a new collision partner can be acquired through smaller collective fluctuations that do not constitute a persistent structural transition. A more complete identification of cage-escape events requires additional positional information and is beyond the scope of the present CCN analysis.

Taken together, the glassy results sharpen the hierarchy suggested by the fluid calculations. Giant-component formation is an early-time process governed primarily by the first few collisions per particle and retains an approximately common form across fluid and glassy regimes. Its characteristic timescale nevertheless depends on density and structural organization. At later times, the CCN becomes increasingly sensitive to caging and structural constraints through the slow acquisition of new collision partners. The cumulative collision network therefore connects short-time interaction connectivity and long-time structural dynamics within a single representation, while clearly separating the timescales on which these two kinds of information emerge.

\section{Conclusions}
In this work, we have introduced the cumulative collision network (CCN) as a particle-level representation of the interaction history of a hard-sphere system. Each particle is represented by a vertex, and an edge is added once a pair of particles has collided. Because these edges are retained, the CCN records the progressive accumulation of distinct collision partners and provides a common framework for examining dynamics across fluid, crystalline, and glassy regimes.

A central result is that different stages of CCN evolution probe qualitatively different aspects of the dynamics. At long times, the network retains clear information about the structural state of the system: fluid particles continually acquire new collision partners, crystalline particles remain confined to a small and approximately fixed neighborhood, and glassy systems exhibiting increasingly constrained and heterogeneous behavior. At much earlier times, however, the dominant process is the formation of a giant connected component. In equilibrium fluids this growth closely resembles the corresponding Erd\H{o}s--R\'enyi random-graph process, despite the geometric and dynamical correlations inherent to hard-sphere collisions. This motivates the use of the giant-component formation time \(t_{1/2}\) as a characteristic timescale for the establishment of extensive interaction connectivity.

Spatial kinetic-energy perturbations reveal that this connectivity timescale is distinct from the timescale of thermal relaxation. By redistributing kinetic energy between a central spherical region and its exterior while holding the total energy and particle configuration fixed, we generate strongly nonequilibrium states without simultaneously altering the underlying structure. The growth of the giant component responds immediately to these perturbations and develops a characteristic two-stage form, while the average collision rate remains significantly displaced from equilibrium for times far exceeding the equilibrium connectivity time \(t_{1/2}^{\rm eq}\). Giant-component formation should therefore be interpreted as an early interaction-connectivity scale—a necessary precursor to global relaxation—rather than as a thermal relaxation time itself.

The glassy regime sharpens this separation of dynamical scales. Despite strong caging and the much slower structural dynamics of dense glasses, the scaled growth of the CCN giant component remains remarkably similar to that observed in fluids and changes only weakly across the glassy density range. The absolute timescale \(t_{1/2}\), however, remains sensitive to density and structural organization, with distinct crystalline and glassy behavior emerging at high packing fraction. At still later times, the slow acquisition of new collision partners directly reflects the constraints imposed by persistent particle cages.

Taken together, these results reveal a hierarchy of dynamical information encoded within a single evolving network:
\begin{gather}
    \tau_\text{connectivity} \ll\tau_\text{therm. relax.}\ll \tau_\text{struct. relax.}.
\end{gather}
The boundaries between these processes need not be sharp, and their associated timescales depend on density, structural state, and preparation protocol. Nevertheless, the CCN provides a useful means of distinguishing them. Giant-component growth is governed predominantly by the earliest collisions and is comparatively insensitive to long-time phase-specific dynamics, whereas later network structure increasingly reflects crystalline order, glassy caging, and the detailed history of particle rearrangements.

More broadly, the construction used here is not specific to hard spheres. A cumulative interaction network can be defined for any system in which the identities and times of pairwise interactions can be recorded. The separation observed here between the establishment of large-scale interaction connectivity and the subsequent relaxation of more detailed dynamical degrees of freedom therefore suggests a potentially useful framework for studying nonequilibrium dynamics in other interacting many-body and complex systems.

\section*{Declaration of AI Use}

The study was conceived, designed, and implemented without the use of artificial intelligence (AI), including the development of the simulation and analysis codes. All figures were generated by the authors using Wolfram Mathematica. ChatGPT (OpenAI) was used to accelerate the drafting and revision of the manuscript and, in the course of this process, provided several valuable suggestions concerning the physical interpretation and presentation of the results.

\bibliography{biblio}
\end{document}